\documentclass[11pt]{article}
\usepackage[margin=1in]{geometry}
\usepackage[T1]{fontenc}
\usepackage{lmodern}
\usepackage{amsmath,amssymb,amsthm,mathtools}
\usepackage{aliascnt}
\usepackage{enumitem}
\usepackage{booktabs,tabularx,array}
\usepackage{microtype}
\usepackage[dvipsnames]{xcolor}
\usepackage[colorlinks=true,linkcolor=MidnightBlue,citecolor=MidnightBlue,urlcolor=MidnightBlue]{hyperref}
\usepackage[capitalize,nameinlink,noabbrev]{cleveref}

\theoremstyle{plain}
\newtheorem{theorem}{Theorem}[section]
\newaliascnt{lemma}{theorem}
\newtheorem{lemma}[lemma]{Lemma}
\aliascntresetthe{lemma}
\newaliascnt{proposition}{theorem}
\newtheorem{proposition}[proposition]{Proposition}
\aliascntresetthe{proposition}
\newaliascnt{corollary}{theorem}
\newtheorem{corollary}[corollary]{Corollary}
\aliascntresetthe{corollary}
\newaliascnt{claim}{theorem}
\newtheorem{claim}[claim]{Claim}
\aliascntresetthe{claim}
\newaliascnt{conjecture}{theorem}
\newtheorem{conjecture}[conjecture]{Conjecture}
\aliascntresetthe{conjecture}
\theoremstyle{definition}
\newaliascnt{definition}{theorem}
\newtheorem{definition}[definition]{Definition}
\aliascntresetthe{definition}
\theoremstyle{remark}
\newaliascnt{remark}{theorem}
\newtheorem{remark}[remark]{Remark}
\aliascntresetthe{remark}
\crefname{conjecture}{Conjecture}{Conjectures}
\crefname{claim}{Claim}{Claims}

\newcommand{\poly}{\mathrm{poly}}

\newcommand{\Ostar}{O^{*}}
\newcommand{\cF}{\mathcal{F}}
\newcommand{\cC}{\mathcal{C}}
\newcommand{\cD}{\mathcal{D}}
\newcommand{\cH}{\mathcal{H}}
\newcommand{\cL}{\mathcal{L}}
\newcommand{\cA}{\mathcal{A}}

\newcommand{\cS}{\mathcal{S}}
\newcommand{\cT}{\mathcal{T}}
\newcommand{\cG}{\mathcal{G}}
\newcommand{\cI}{\mathcal{I}}
\newcommand{\F}{\mathbb{F}}
\newcommand{\Q}{\mathbb{Q}}
\newcommand{\N}{\mathbb{N}}
\newcommand{\one}{\mathbf{1}}
\newcommand{\cost}{\mathrm{cost}}
\newcommand{\rank}{\operatorname{rank}}
\newcommand{\dist}{\operatorname{dist}}

\newcommand{\Bin}{\operatorname{Bin}}
\newcommand{\ceil}[1]{\lceil #1\rceil}
\newcommand{\floor}[1]{\lfloor #1\rfloor}
\newcommand{\abs}[1]{\lvert #1\rvert}
\newcommand{\norm}[1]{\lVert #1\rVert}

\newcommand{\Ex}{\mathop{\mathbb{E}}}
\newcommand{\coef}[1]{[#1]\,}
\newcommand{\YES}{\textup{\textsc{yes}}}
\newcommand{\NO}{\textup{\textsc{no}}}
\newcommand{\SC}{\textup{\textsc{Set Cover}}}
\newcommand{\SeCoCo}{\textsf{SeCoCo}}
\newcommand{\LogSeCoCo}{\textsf{Log-SeCoCo}}

\title{Refuting the Set Cover Conjecture\\via Decision Sparsification}
\author{Lin Chen, Yuchen Mao, Guochuan Zhang\footnote{\{chenlin198662,maoyc,zgc\}@zju.edu.cn, Zhejiang University}}
\date{\today}

\begin{document}
\maketitle

\begin{abstract}
In \SC{} we are given a universe of $n$ elements, a family of $m$ sets, and a budget $t$, and we must decide whether at most $t$ sets cover the universe. We study instances in which every set has at most $k$ elements.

Our main tool is a \emph{decision sparsifier}. Fix one minimum cover $\cC^\star$ by a consistent tie-breaking rule. We show that every subfamily of $\cC^\star$ is the unique optimal cover of its own union, so small pieces of $\cC^\star$ can be recovered by solving Set Cover on small universes. Assembling these pieces, for every fixed $k$ and $\varepsilon>0$ we deterministically construct, in time $2^{\varepsilon n}\poly(|I|)$, at most $2^{\varepsilon n}$ subinstances with $O_{k,\varepsilon}(n)$ sets each, one of which contains $\cC^\star$ whenever the input is a \YES{} instance.

Combined with the subexponential algorithm for sparse 3-SAT~\cite{oai,anth}, this gives a deterministic $2^{o(n)}\poly(|I|)$-time algorithm for every fixed $k$, refuting the Set Cover Conjecture of Cygan et al. Rational interpolation of an \emph{ownership polynomial} of incidence degree $O(n)$ sharpens the fixed-width running time to $2^{O_k(n(\log\log n)^2/\sqrt{\log n})}\poly(|I|)$ and extends deterministic subexponential time to every width $k=o(\log n)$. A characteristic-two variant gives a randomized algorithm with one-sided error and running time $2^{(0.999993+o(1))n}\poly(|I|)$ for $k\le 0.0169\log n$. The logarithmic-width conjecture involves larger width coefficients and remains open. The three width guarantees also hold for budgeted Set Partitioning.
\end{abstract}

\section*{AI statement} The high-level proof route was designed by the authors. The authors work together with GPT Astra Ultra to develop the sparsification theorem (Theorem~\ref{thm:sparsifier-informal}) for Set Cover. The technical details, especially the adaption of techniques from the recent subexponential time algorithm for SAT, are all attributed to GPT Astra Ultra.  GPT and Claude were used for drafting the paper and also verifying this paper’s main results through Lean 4. The authors take full responsibility for the entire content, technical claims, and integrity of the paper.

\clearpage

\tableofcontents

\clearpage

\section{Introduction}\label{sec:intro}

In the \SC{} problem the input is a universe $U=[n]$, an indexed family $\cF=(S_1,\ldots,S_m)$ of subsets of $U$, and a budget $t\in\N$. The question is whether there is a set $P\subseteq[m]$ of at most $t$ indices with $\bigcup_{i\in P}S_i=U$, i.e., whether there are at most $t$ subsets whose union is $U$. The selected sets may overlap. A textbook dynamic program over subsets of $U$ (pick a set through the first uncovered element and recurse on the rest) solves \SC{} in time $2^n\poly(n,m)$. When $m\gg n$ this is far better than trying all $2^m$ subfamilies, and the long-standing question is whether the exponent can be lowered to $(1-\delta)n$ for a constant $\delta>0$.

The \emph{width} of an instance is $k=\max_i\abs{S_i}$. A small width bounds the size of a single set, while an element may still lie in arbitrarily many sets. Koivisto's partitioning algorithm gives deterministic time $\Ostar(2^{(1-1/(2k))n})$ for $k\ge2$ by taking the downward closure of the input family~\cite{koivisto,cygan}; this explicit form of the bound is the one stated by Alman, Li, and Pratt~\cite{alp}. Alman, Li, and Pratt~\cite{alp} give a randomized algorithm with exponent coefficient $1-1/k+O(k^{-3/2})$ for fixed $k$, using exponential space. Both improvements over the subset dynamic program vanish as $k$ grows. A separate result of Nederlof~\cite{nederlof} gives a randomized saving of $\Omega(\sigma^4)$ in the exponent for deciding whether there is a cover of size at most $\sigma n$, with no width restriction.

Cygan et al.~\cite{cygan} conjectured that no fixed saving works at all fixed widths. Krauthgamer and Trabelsi~\cite{kt} studied a weaker variant, allowing the hard instances to have width $O(\log n)$. Cygan et al.~\cite[Theorem~1.2]{cygan} showed that \SeCoCo{} implies tight lower bounds for Steiner Tree, Connected Vertex Cover, Set Partitioning, and Subset Sum. Krauthgamer and Trabelsi~\cite{kt} related \LogSeCoCo{} to tree pattern detection and Directed Hamiltonicity. In the following statements, $\Ostar(\cdot)$ hides factors polynomial in the instance length.

\begin{conjecture}[\SeCoCo{}, Cygan et al.~\cite{cygan}]\label{conj:secoco}
For every $\delta\in(0,1)$ there is an integer $k$ such that \SC{} restricted to width $k$ has no $\Ostar(2^{(1-\delta)n})$-time algorithm.
\end{conjecture}

\begin{conjecture}[\LogSeCoCo{}, Krauthgamer and Trabelsi~\cite{kt}]\label{conj:logsecoco}
There is a function $\Delta(\delta,n)$ and an absolute constant $C>0$ such that, for every $\delta\in(0,1)$, we have $\Delta(\delta,n)\le C\delta^{-1}\log n$ for all sufficiently large $n$, and \SC{} restricted to width at most $\Delta(\delta,n)$ has no $\Ostar(2^{(1-\delta)n})$-time algorithm, even with bounded-error randomization.
\end{conjecture}

Our refutation of \cref{conj:secoco} is deterministic, so it applies whether the conjecture is stated for deterministic or for bounded-error randomized algorithms. Our results leave \LogSeCoCo{} open.

\subsection{Our results}\label{sec:results}

Throughout, logarithms are to base $2$, and $\poly(|I|)$ denotes a polynomial in the length of the explicitly encoded instance. A \emph{fixed saving} means a running time $\Ostar(2^{(1-\delta)n})$ for a constant $\delta>0$ independent of $n$. A bound such as $2^{n-n/\log n}$ has a vanishing saving.

\begin{theorem}[Main theorem]\label{thm:main}
Let $I=(U,\cF,t)$ be a \SC{} instance with $\abs{U}=n$ and width $k\ge1$. For all sufficiently large $n$ the following hold.
\begin{enumerate}[label=\textup{(\roman*)},ref=\textup{(\roman*)}]
\item\label{it:fixed} \textbf{Fixed width.} For every fixed $k$ there is a deterministic algorithm running in time
\[
2^{O_k\left(n(\log\log n)^2/\sqrt{\log n}\right)}\poly(|I|).
\]
In particular \SC{} of every fixed width is solvable in time $2^{o(n)}\poly(|I|)$.
\item\label{it:little} \textbf{Sublogarithmic width.} If $k=k(n)=o(\log n)$, there is a deterministic algorithm running in time $2^{o(n)}\poly(|I|)$.
\item\label{it:log} \textbf{Logarithmic width.} If $k\le 0.0169\log n$, there is a randomized algorithm with one-sided error (it never accepts a \NO{} instance) running in time $2^{(0.999993+o(1))n}\poly(|I|)$. If $k\le(\log n)/64$, the running time improves to $2^{(0.99949+o(1))n}\poly(|I|)$. These algorithms use exponential space.
\end{enumerate}
\end{theorem}

All three parts use the combinatorial decision sparsifier in \cref{sec:sparsifier}. Combining the sparsifier with the subexponential algorithm for sparse 3-SAT gives a short proof of the fixed-width refutation in \cref{sec:fixed}. Rational interpolation of the ownership polynomial gives the stated bound in part~\ref{it:fixed} and the extension to growing width in part~\ref{it:little} (\cref{sec:sublog}). Part~\ref{it:log} uses two-group interpolation over a field of characteristic two (\cref{sec:log}). The minimum cover size can be found with $O(\log n)$ decision calls, amplifying the success probability in part~\ref{it:log} as needed. We adapt the algorithms to budgeted Set Partitioning in \cref{sec:partitioning}.

\begin{corollary}\label{cor:secoco}
The Set Cover Conjecture (\cref{conj:secoco}) is false, already for deterministic algorithms: the single saving $\delta=1/2$ is achieved at every fixed width.
\end{corollary}

\begin{proof}
For every fixed $k$, \cref{prop:fixed-sat} gives $2^{o(n)}\poly(|I|)$ time, so the same saving $\delta=1/2$ works at every fixed width. This route uses only the decision sparsifier, which is self-contained, and the sparse 3-SAT theorem (\cref{thm:sparse3sat}); it does not use rational interpolation. \Cref{thm:main}\ref{it:fixed} gives a sharper bound. A trie can remove duplicates in $O(m\poly(n))$ time. The remaining family has $n^{O(k)}$ sets, so the bound also gives $O(m\poly(n))+2^{o(n)}$ time for fixed $k$.
\end{proof}

\begin{remark}[Quantifiers]\label{rem:quantifiers}
\LogSeCoCo{} allows the hard width to grow like $\log n$, so it is a weaker hardness assumption than \SeCoCo{}. By monotonicity in the width, its negation is that for every constant $C>0$ there exists a saving $\delta\in(0,1)$ achievable at width at most $\floor{C\delta^{-1}\log n}$. In particular, one fixed saving valid at width $\floor{C\log n}$ for every constant $C$ suffices.
\end{remark}

\Cref{cor:secoco} achieves one saving at every fixed width. At logarithmic width, \cref{thm:main}\ref{it:log} achieves a fixed saving up to the multiplier $0.0169$. The sufficient inequalities of \cref{sec:log} give a numerical estimate of $0.01691$ for the largest multiplier obtainable with those inequalities. Consequently, our results leave \LogSeCoCo{} open.

\subsection{Overview of the techniques}\label{sec:overview}

If we are only interested in refuting \SeCoCo{} and do not care about the specific running time, then the basic idea is simple. We first establish a result (see Theorem~\ref{thm:sparsifier-informal}) similar to the sparsification lemma in SAT~\cite{ipz}. Note that Set Cover can be solved trivially in $2^{O(m)}$ time where $m$ is the number of sets. So the challenge lies in that $m$ can be huge compared to the number of elements $n$. Hence, we establish a sparsification theorem for set cover which decomposes a given Set Cover instance into roughly $2^{\varepsilon n}$ subinstances, where each subinstance consists of roughly $O(n)$ sets. Then we solve each subinstance by reducing it to a SAT instance and run the subexponential time algorithm for SAT. 

\begin{theorem}[Decision sparsifier, informal; see \cref{thm:sparsifier,cor:fixedsparse}]\label{thm:sparsifier-informal}
	For every fixed $k$ and $\varepsilon>0$ there is a deterministic algorithm that, given a \SC{} instance of width $k$ on $n$ elements, runs in time $2^{\varepsilon n}\poly(|I|)$ and outputs at most $2^{\varepsilon n}$ subfamilies, each with $O_{k,\varepsilon}(n)$ sets, one of which contains a minimum set cover whenever the instance is a \YES{} instance.
\end{theorem}

To the best of our knowledge, this is the first sparsification
lemma for Set Cover that reduces the number of sets to linear
in the universe size while preserving the decision answer.
We remark that Impagliazzo et al.~\cite[Theorem~1]{ipz}
stated their sparsification lemma for a problem they called
$k$-Set Cover, which corresponds to $k$-Hitting Set in modern
terminology. Directly
applying their result via duality would require bounded element
frequency and would incur an exponential dependence on the
number of sets. To the best of our knowledge, no analogous
sparsification lemma for bounded-width Set Cover was previously
known.

Our proof is purely combinatorial and does not invoke the SAT sparsification lemma. The main idea is to represent a minimum set cover as a clique in a hypergraph with few edges.

\paragraph{From Set Cover to hypergraph cliques.} Fix a parameter $1\le\ell\le n/k$, to be chosen later. An instance can have several minimum covers, so we give the sets simple costs under which the cheapest cover is a minimum cover and is unique. Let it be $S_{i_1},\ldots,S_{i_t}$. Then any $\ell$ of these sets, say $S_{i_1},\ldots,S_{i_\ell}$, are also the cheapest cover of their union $\bigcup_{h=1}^{\ell}S_{i_h}$. Since every set has at most $k$ elements, this union has at most $k\ell$ elements.

Next, a dynamic program computes the cheapest cover of every set $X$ of at most $k\ell$ elements. The bound on $\abs{X}$ lets it run in time roughly $\binom{n}{\le k\ell}$. Whenever $X=\bigcup_{h=1}^{\ell}S_{i_h}$, it returns exactly the sets $S_{i_1},\ldots,S_{i_\ell}$.

We now build an $\ell$-uniform hypergraph whose vertices are the sets $S_i$. The vertices $S_{j_1},\ldots,S_{j_\ell}$ form an edge if and only if they are the cheapest cover of $X=\bigcup_{h=1}^{\ell}S_{j_h}$. Every $\ell$ of the sets $S_{i_1},\ldots,S_{i_t}$ in the cheapest cover form an edge, so these sets form a clique. It remains to find this clique.

\paragraph{Finding cliques via short lists.} Let $\cH$ be the hypergraph and $e(\cH)$ its number of edges. We produce at most $e(\cH)$ short lists of vertices, each of bounded size depending on $\ell$, such that every clique of $\cH$ is contained in some list. It then suffices to search for a cover within each list, and each list is a sparsified \SC{} instance. The lists are computed by recursively branching on a vertex of minimum degree, combining techniques of Eppstein et al.~\cite{els} and Geerts et al.~\cite{ggv}. For a vertex $v$ there are two possibilities. Either $v$ is not in the target clique, and we can remove it together with all edges that contain it, or $v$ is in the target clique, and we can restrict attention to the edges containing $v$. Every edge belongs to exactly one branch. Each root-to-leaf path yields one list, so there are at most $e(\cH)$ lists.

\subsection{Further related work}\label{sec:context}

\paragraph{Consequences of the conjectures.}
The lower bounds of Cygan et al.~\cite[Theorem~1.2]{cygan} mentioned above are the following: under \SeCoCo{}, none of these algorithms exist for any constant $\delta>0$; here $P$ denotes a polynomial in the instance length.

\begin{center}\small
\begin{tabularx}{\linewidth}{@{}l X l@{}}
\toprule
\textbf{Problem} & \textbf{Parameter} & \textbf{Excluded running time}\\
\midrule
Steiner Tree & $p$ = budget on the number of vertices of a connected subgraph containing all terminals & $2^{(1-\delta)p}P$\\
Connected Vertex Cover & $p$ = maximum size of the connected vertex cover & $2^{(1-\delta)p}P$\\
Set Partitioning & $n$ = number of elements to be covered by pairwise disjoint sets & $2^{(1-\delta)n}P$\\
Subset Sum & $T$ = target value, encoded in binary & $T^{1-\delta}P$\\
\bottomrule
\end{tabularx}
\end{center}

These reductions transfer improvements from the target problems to \SC{}. For Subset Sum there is also a SETH-based lower bound excluding $T^{1-\delta}2^{o(p)}$ for $p$ items~\cite{abhs}. The SAT algorithms discussed below refute SETH. Figure~1 of Krauthgamer and Trabelsi~\cite{kt} records that a $T^{1-\delta}\poly(p,\log T)$-time algorithm for Subset Sum would refute \LogSeCoCo{}. \Cref{app:subset} gives a direct, single-instance version of that reduction.

Krauthgamer and Trabelsi~\cite[Theorems~1.3--1.5]{kt} prove that a fixed saving for detecting an undirected tree pattern on $p$ vertices would give a fixed saving for \SC{} of unrestricted width. In the other direction, their reduction for spanning directed tree patterns takes $\Delta=\lceil(81/\delta)\log \widetilde n\rceil$ for a graph on $\widetilde n$ vertices and a \SC{} solver with saving $\delta$. The same cutoff suffices for Directed Hamiltonicity by using the path-segment version of the construction. A refutation of \LogSeCoCo{} supplies a solver at the required width by \cref{rem:quantifiers}, using any $C>81$ to absorb rounding.

\paragraph{ETH, SETH and CNF-SAT.}
The Exponential Time Hypothesis (ETH) asserts that 3-SAT on $N$ variables requires time $2^{\Omega(N)}$, and the Strong ETH (SETH) asserts that the optimal exponent for $k$-SAT tends to $1$ as $k$ grows. The deterministic exact-counting algorithms of OpenAI~\cite{oai} and Anthropic~\cite{anth} run in subexponential time for every fixed clause width, refuting ETH, SETH, and their counting analogues. Our first fixed-width proof uses their sparse 3-SAT theorem (\cref{thm:sparse3sat}). Whether CNF-SAT of unbounded width and arbitrary density has a fixed saving in the number of variables is a separate open question~\cite{li}.

\paragraph{Hitting Set and parity.}
Cygan et al.~\cite[Theorems~1.1, 1.3 and~4.3]{cygan} relate SETH to bounded-width \emph{Hitting Set}, which asks for a set of elements that meets every input set, and relate parity-SETH to the parity of the number of \emph{all} set covers. Transposing the incidence matrix exchanges the roles of sets and elements and therefore changes the exponential parameter, so their decision results give no parameter-preserving equivalence between SAT and minimum \SC{} on $n$ elements. For the parity of all covers, an exact identity through monotone CNF is available (\cref{sec:sat}); our algorithms address the budgeted decision problem.

\paragraph{Tensor rank.}
The asymptotic rank of a tensor is the limiting per-copy rank of its tensor powers. Bj\"orklund and Kaski~\cite{bk} proved that Strassen's asymptotic rank conjecture and \SeCoCo{} cannot both hold, and Pratt~\cite{pratt} strengthened the connection via balanced tripartitions. OpenAI's matrix-multiplication manuscript~\cite{omega} gives a counterexample to the general tight-tensor rank prediction. Liu~\cite{liu} proves a $2^{3a-O(\log a)}$ lower bound on the asymptotic rank of the tensor that encodes partitions of $3a$ elements into three $a$-sets; that tensor carries an independent weight for every $a$-set in each of three lists. Our algorithm works directly with the input family and preserves a single optimum, so it needs no rank upper bound for that tensor.

\subsection{Organization}
\Cref{sec:prelims} fixes notation and collects the external results we use. \Cref{sec:sparsifier} proves the decision sparsifier, and \cref{sec:fixed} uses it with sparse 3-SAT to give a first proof of the fixed-width refutation. \Cref{sec:sublog} proves parts~\ref{it:fixed} and~\ref{it:little}, and \cref{sec:log} proves part~\ref{it:log}. \Cref{sec:partitioning} treats budgeted Set Partitioning. \Cref{sec:discussion} compares the dependence on width with SAT and lists open problems. \Cref{app:sat} derives the SAT width bounds, and \cref{app:subset} gives the reduction from logarithmic-width \SC{} to Subset Sum.

\section{Preliminaries}\label{sec:prelims}

\subsection{Notation and model}

We write $[n]=\{1,\ldots,n\}$. All logarithms are to base $2$ unless written $\ln$, and $L=\log n$. The binary entropy function is $H(x)=-x\log x-(1-x)\log(1-x)$ for $x\in(0,1)$, with $H(0)=H(1)=0$. We write $\binom{n}{\le r}=\sum_{j=0}^{r}\binom{n}{j}$. For a set $X$ we write $\one_X$ for its characteristic vector, and for a polynomial $f$ and a monomial $x^\alpha$ we write $\coef{x^\alpha}f$ for the coefficient of $x^\alpha$ in $f$. Subscripts on $O(\cdot)$ indicate the parameters the hidden constant may depend on. The notation $\Ostar(\cdot)$ suppresses factors polynomial in the instance length.

\paragraph{Set Cover.} An instance is $I=(U,\cF,t)$ with $U=[n]$, $\cF=(S_1,\ldots,S_m)$ and $t\in\N$. Sets are indexed, so equal sets with different indices are different. For $P\subseteq[m]$ we write $S_P=\bigcup_{i\in P}S_i$, and $P$ \emph{covers} $X\subseteq U$ if $X\subseteq S_P$. The \emph{width} is $k=\max_i\abs{S_i}$. The \emph{frequency} of an element $u$ is $\deg(u)=\abs{\{i:u\in S_i\}}$, and an \emph{incidence} is a pair $(u,S_i)$ with $u\in S_i$. We write $\norm{\cF}=\sum_i\abs{S_i}$ for the number of incidences. A \emph{restriction} of $I$ to $\cL\subseteq\cF$ is the instance $(U,\cL,t)$; a \YES{} answer for a restriction is a \YES{} answer for $I$.

\paragraph{Normalization.} If $U=\emptyset$ the instance is trivially \YES{}, and if some element lies in no set it is \NO{}. We therefore assume that every element lies in some set and discard empty sets. Since assigning one set to each element gives a cover, the minimum cover size is at most $n$, and we may assume $t\le n$.

\paragraph{Model.} Inputs are given explicitly. We use a random-access machine with polynomial bit cost per operation on the numbers involved; all integers and field elements that appear have polynomially bounded bit length, and we bound them where needed. A randomized algorithm has \emph{one-sided error} if it rejects every \NO{} instance and accepts every \YES{} instance with probability at least $2/3$. In the growing-width results, the polynomial $\poly(|I|)$ can be taken to have an absolute degree.

\subsection{Standard tools}

We use the following standard facts.
\begin{itemize}
\item \emph{Binomial entropy bound.} For $0\le\alpha\le1/2$, $\binom{n}{\le\alpha n}\le 2^{H(\alpha)n}$. Also $\binom{n}{\le r}\le(en/r)^r$ for $1\le r\le n$, and $H(x)\le x\log(1/x)+x\log e$.
\item \emph{Hoeffding's inequality.} If $Z=\sum_i Z_i$ for independent $Z_i\in[a_i,b_i]$, then $\Pr[\abs{Z-\Ex Z}\ge\lambda]\le2\exp\bigl(-2\lambda^2/\sum_i(b_i-a_i)^2\bigr)$.
\item \emph{Schwartz--Zippel lemma.} A nonzero polynomial of total degree $d$ over a field $\F$ vanishes at a uniformly random point of $\F^N$ with probability at most $d/\abs{\F}$.
\end{itemize}

\subsection{Sparse 3-SAT and rational interpolation}\label{sec:imported}

The following two results are used as black boxes. At the time of writing they have not been independently verified, and our results that use them are conditional on their correctness. The decision sparsifier (\cref{sec:sparsifier}) and the logarithmic-width algorithm (\cref{sec:log}) do not use them. The fixed-width refutation (\cref{cor:secoco}) uses only \cref{thm:sparse3sat}. Parts~\ref{it:fixed} and~\ref{it:little} of \cref{thm:main} use \cref{thm:interp}.

\begin{theorem}[Sparse 3-SAT~\cite{oai,anth,ss}]\label{thm:sparse3sat}
For every constant $\alpha>0$, satisfiability of a 3-CNF formula with $N$ variables and at most $\alpha N$ clauses can be decided deterministically in time $2^{O_\alpha(N/\sqrt{\log N})}$.
\end{theorem}

This follows from the exact-counting results of OpenAI~\cite{oai} and Anthropic~\cite{anth}; it is also stated by Strassle and Subercaseaux~\cite[Fact~1.1]{ss}. They also simulate $N$ nondeterministic steps in time $2^{O(N/\sqrt{\log N})}$. Applying that simulation directly to a verifier that scans the whole family would charge for every input incidence; our short lists let us apply the SAT theorem with a controlled number of variables.

The second result is the rational interpolation method of OpenAI~\cite{oai}. We use Lemma~4.7 to construct the layout, Lemma~4.6 for the common denominator and coefficient bound, and Proposition~3.4 to count over a commutative $\Q$-algebra. The last proposition bounds algebra operations and factor evaluations. The application below accounts for their bit cost.

\begin{theorem}[Rational interpolation~\cite{oai}]\label{thm:interp}
Let $\cA$ be a commutative $\Q$-algebra and let $\Phi=\prod_{f=1}^F\Phi_f$ be a product of $F$ polynomials over $\cA$ in Boolean variables $x_1,\ldots,x_N$. Suppose that
\begin{itemize}
\item each factor $\Phi_f$ depends only on a \emph{scope} of at most $w$ variables, each variable lies in at most $\Delta$ scopes, and the total scope length $M$ satisfies $N\le M\le\Delta N$;
\item if every occurrence of a variable in every factor is replaced by its own formal \emph{incidence variable}, the resulting product, computed in $\cA$, has degree at most $d$ in the incidence variables.
\end{itemize}
Let $r\ge2$ and $1\le R<Q$ be integers, let $D=r^{2Q}$ and $0<\tau\le1/2$, and assume
\[
2(\Delta+w)D^2\le M,\qquad 2Qr^2\le N,
\]
and that some interval of $R$ consecutive integers in $[0,Q]$ has probability at least $1-\tau/(r\Delta)$ under $\Bin\bigl(Q,\tfrac{r-1}{2r}\bigr)$. Let $q=\floor{dR/Q}$. Then $\sum_{x\in\{0,1\}^N}\Phi(x)$ can be computed deterministically with
\begin{equation}\label{eq:interp-cost}
\Biggl(\,\sum_{j=0}^{\min(q,N)}2^j\binom{N}{j}\Biggr)\cdot(2D+1)^{2\tau N}\cdot2^{2N/r}\cdot\poly(N,M,F,Q,D,d)
\end{equation}
algebra operations and evaluations of the factors on truncated Taylor polynomials of order $q$. Empty scopes are allowed, so the number $F$ of factors is accounted for separately from $M$. The interpolation rows have degree at most $R-1$, common denominator $(R-1)!\,Q!$, and coefficients of polynomial bit length. The bit complexity of the algebra operations must be accounted for separately.
\end{theorem}

Briefly, the method assigns the factors to one of $r$ variable groups at each of $Q$ interpolation nodes. Fixing shared linear measurements separates the Boolean sum into local sums, and finite differences give the Taylor coefficients at each node. A polynomial of degree at most $dR$ is determined by $Q$ expansions up to order $q$, since $Q(q+1)>dR$. The three factors in~\eqref{eq:interp-cost} pay for the finite differences, the possible measurement values, and the largest local Boolean enumeration.

\begin{remark}[Degree in the algebra]\label{rem:degree}
The degree $d$ in \cref{thm:interp} is the degree of the product computed in $\cA$, that is, after imposing the relations of $\cA$; this allows the product in \cref{sec:sublog} to have many factors while keeping $d=O(n)$. We record why this is the relevant quantity. Write the incidence-variable product as $\widetilde\Phi=\sum_{\alpha}a_\alpha v^\alpha$ with $a_\alpha\in\cA$, where only monomials with $a_\alpha\ne0$ in $\cA$ are listed, so $\abs{\alpha}\le d$ for every listed $\alpha$. The method substitutes for each incidence variable an interpolation row, a polynomial of degree at most $R-1$ in the interpolation variable $T$ whose coefficients are linear forms in the Boolean variables. Substitution is a ring homomorphism over $\cA$, so the substituted product equals $\sum_\alpha a_\alpha\prod_{e}\mathrm{row}_e(T)^{\alpha_e}$, and a monomial $v^\alpha$ contributes $T$-degree at most $\abs{\alpha}(R-1)\le d(R-1)$. The monomials with $a_\alpha=0$ in $\cA$ contribute nothing, whatever their degree. Hence, after summing over the Boolean variables, the interpolated polynomial has $T$-degree at most $d(R-1)<dR$, and $Q(q+1)>dR$ expansions of order $q$ at the $Q$ nodes determine it. In the outline of the method given after \cref{thm:interp}, this is where the degree hypothesis enters.
\end{remark}

\begin{corollary}[Interpolation parameters]\label{cor:interp-parameters}
Under the scope and degree assumptions of \cref{thm:interp}, let $\lambda=\ceil{\log N}$ and $G=\ceil{\log(\Delta+w+2)}+2\ceil{\log(\lambda+2)}$. For an integer $1\le b\le\log\lambda$ with $bG=o(\lambda)$, one can take $q=O(d\sqrt{bG/\lambda})$ and use at most
\begin{equation}\label{eq:interp-parameters}
\Biggl(\sum_{j=0}^{\min(q,N)}2^j\binom Nj\Biggr)\,2^{2N/2^b+O(N/\lambda)}\,\poly(N,M,F,d)
\end{equation}
algebra operations and factor evaluations. In particular, if $d/N=O(\beta)$ for $\beta\ge1$ and $\beta^2G=o(\lambda)$, the bound is $2^{o(N)}\poly(N,M,F,d)$.
\end{corollary}

\begin{proof}
Take $r=2^b$, $Q=\floor{\lambda/(16b)}$, $\tau=\lambda^{-2}$ and $R=\ceil{C\sqrt{QG}}$ for a sufficiently large absolute constant $C$. Then $D\le 2^{\lambda/8}$. Since $b\ge1$ and $\log(\Delta+w+2)\le G$, the assumption $bG=o(\lambda)$ gives $\Delta+w=N^{o(1)}$, so $2(\Delta+w)D^2\le N\le M$. Also $2Qr^2=O(\lambda^3)\le N$. Since $R/Q=O(\sqrt{bG/\lambda})=o(1)$, the interval of $R$ integers centered to within one of the binomial mean lies in $[0,Q]$. Its missed probability is at most $2\exp(-R^2/(8Q))$ by Hoeffding's inequality. This is at most $\tau/(r\Delta)$ since $\log(r\Delta/\tau)=O(G)$.

Now $q\le dR/Q$ and $\tau\log(2D+1)=O(1/\lambda)$, giving~\eqref{eq:interp-parameters}. For the last assertion choose $b=\floor{\min\{\log\lambda,\sqrt{\lambda/(\beta^2G)}\}}$. Then $b\to\infty$ and $b\beta^2G/\lambda=o(1)$, so $q=o(N)$. The binomial entropy bound makes the sum in~\eqref{eq:interp-parameters} subexponential.
\end{proof}

\section{Decision sparsification}\label{sec:sparsifier}

Throughout this section $I=(U,\cF,t)$ is a normalized instance of width $k$.

\subsection{A canonical minimum cover}

\begin{definition}[Canonical costs]\label{def:cost}
Give index $i\in[m]$ the cost $c_i=2^m+2^{i-1}$, and for $P\subseteq[m]$ let $\cost(P)=\sum_{i\in P}c_i=\abs{P}\,2^m+\sum_{i\in P}2^{i-1}$. For $X\subseteq U$ let $\cC(X)$ denote the cheapest $P\subseteq[m]$ that covers $X$, and let $\cC^\star=\cC(U)$.
\end{definition}

The second summand of $\cost(P)$ is less than $2^m$ and is the binary encoding of $P$. Hence distinct subfamilies have distinct costs, so $\cC(X)$ is well defined, and a family with fewer sets is always cheaper. In particular $\cC^\star$ is a minimum-cardinality cover, and $I$ is a \YES{} instance if and only if $\abs{\cC^\star}\le t$. All costs have $O(m)$ bits.

\begin{lemma}[Replacement lemma]\label{lem:replace}
For every $P\subseteq\cC^\star$ we have $\cC(S_P)=P$.
\end{lemma}

\begin{proof}
Let $D=\cC(S_P)$. Replacing $P$ by $D$ gives a cover of $U$ of cost at most $\cost(\cC^\star)-\cost(P)+\cost(D)$. Optimality of $\cC^\star$ therefore gives $\cost(D)\ge\cost(P)$. Since $P$ covers $S_P$, equality holds and the distinct costs force $D=P$.
\end{proof}

\paragraph{Example.} On $U=[5]$, take the four sets $S_1=\{1,2\}$, $S_2=\{2,3\}$, $S_3=\{3,4\}$, and $S_4=\{4,5\}$. Every cover needs $S_1$ and $S_4$, and either $S_2$ or $S_3$ covers the remaining element $3$. The canonical cover is $\{1,2,4\}$ because $c_2<c_3$. Its subfamily $\{1,2\}$ is also the canonical cover of $\{1,2,3\}$. The local problem permits $\{1,3\}$ as a competitor even though $S_3$ reaches outside $\{1,2,3\}$. The same comparison $c_2<c_3$ selects $\{1,2\}$.

\subsection{Canonical covers of all small sets}

\begin{lemma}\label{lem:smalldp}
For every $r\le n$, the canonical covers $\cC(X)$ of all $X\subseteq U$ with $\abs{X}\le r$ can be computed in time $\binom{n}{\le r}\poly(|I|)$.
\end{lemma}

\begin{proof}
Let $\mathrm{opt}(X)=\cost(\cC(X))$, with $\mathrm{opt}(\emptyset)=0$. For nonempty $X$, choose $u\in X$ and use
\begin{equation}\label{eq:rec}
\mathrm{opt}(X)=\min_{i:\,u\in S_i}\bigl(c_i+\mathrm{opt}(X\setminus S_i)\bigr).
\end{equation}
Deleting a set $S_i$ through $u$ from $\cC(X)$ leaves a cover of $X\setminus S_i$, so the minimum is at most $\mathrm{opt}(X)$. Conversely, adjoining $i$ to $\cC(X\setminus S_i)$ gives a cover of $X$ costing at most the candidate value. This proves the recurrence and recovers $\cC(X)$ from any minimizing index.

Process the $\binom{n}{\le r}$ states in increasing order of size, indexing each by size and combinatorial rank. Each state takes $\poly(|I|)$ time, and following at most $r$ minimizing indices reconstructs its cover.
\end{proof}

\subsection{Covering cliques by short lists}

An \emph{$\ell$-uniform hypergraph} $\cH$ on vertex set $[m]$ is a set of $\ell$-subsets of $[m]$, called edges; $e(\cH)$ is the number of edges. A \emph{clique} of $\cH$ is a vertex set $K$ with $\abs{K}\ge\ell$ all of whose $\ell$-subsets are edges.

\begin{lemma}[Clique covering]\label{lem:cliques}
Let $\cH$ be an $\ell$-uniform hypergraph on $[m]$ with $0<e(\cH)\le\binom{B}{\ell}$ for an integer $B\ge\ell$. Then one can compute, in time $e(\cH)\poly(m)$, at most $e(\cH)$ lists $\cL_1,\ldots,\cL_N\subseteq[m]$, each of size at most $B$, such that every clique of $\cH$ is contained in some $\cL_j$.
\end{lemma}

\begin{proof}
Discard isolated vertices and output the remaining vertex set once it has size at most $B$, omitting the empty list. While there are $M>B$ vertices and $e$ edges, take a minimum-degree vertex $v$. Its degree is positive and at most
\[
\frac{\ell e}{M}<\binom{B-1}{\ell-1}.
\]
Thus the link $\cH_v=\{E\setminus\{v\}:v\in E\in\cH\}$ meets the hypothesis for $(\ell-1,B-1)$. Recurse on the link, append $v$ to its lists, and delete $v$, its edges, and any newly isolated vertices before continuing. For $\ell=1$ there are at most $B$ non-isolated vertices, so no recursive call is needed.

The edges inside a clique $K$ survive until the procedure chooses its first vertex $v$. Then $K\setminus\{v\}$ is a clique in the link, and induction puts $K$ in a list returned at that step. Every clique that survives to the end lies in the final list.

The links and the final remainder partition the input edges of each call, via $E\setminus\{v\}\leftrightarrow E$ in a link. By induction each link returns at most one list per edge, and a nonempty remainder consumes at least one edge. This also bounds the total number of edges handled at any depth by $e(\cH)$. With at most $m$ depths and $\poly(m)$ work per edge per call, the running time is $e(\cH)\poly(m)$.
\end{proof}

\subsection{The sparsifier}

\begin{theorem}[Decision sparsifier]\label{thm:sparsifier}
Let $1\le\ell\le n/k$ and $V=\binom{n}{\le k\ell}$. There is a deterministic algorithm that runs in time $V\poly(|I|)$ and outputs at most $V$ lists $\cL_1,\ldots,\cL_N\subseteq[m]$ with
\begin{equation}\label{eq:menu}
N\le V,\qquad \abs{\cL_j}\le\min\bigl\{m,\;\ell\,\ceil{V^{1/\ell}}\bigr\}\quad\text{for all }j,
\end{equation}
such that $\cC^\star\subseteq\cL_j$ for some $j$ if the instance is feasible. In particular, $I$ is a \YES{} instance if and only if some restriction $(U,\{S_i\}_{i\in\cL_j},t)$ is a \YES{} instance.
\end{theorem}

\begin{proof}
Compute $\cC(X)$ for all $\abs{X}\le k\ell$ by \cref{lem:smalldp}. Let $\cH$ be the $\ell$-uniform hypergraph on $[m]$ whose edges are the distinct families $\cC(X)$ with $\abs{\cC(X)}=\ell$; then $e(\cH)\le V$. Every $\ell$-subset $P\subseteq\cC^\star$ has $\abs{S_P}\le k\ell$ and, by \cref{lem:replace}, $\cC(S_P)=P$, so $P$ is an edge. Moreover $\abs{\cC^\star}\ge\ceil{n/k}\ge\ell$. Hence $\cC^\star$ is a clique of $\cH$, and in particular $e(\cH)>0$.

Let $B=\ell\ceil{V^{1/\ell}}$. Compute $\ceil{V^{1/\ell}}$ by binary search for the least integer $a$ with $a^\ell\ge V$. Since $\binom{B}{\ell}\ge(B/\ell)^\ell\ge V$, \cref{lem:cliques} gives at most $V$ lists of size at most $B$, one of which contains $\cC^\star$. If $B\ge m$ we output the single list $[m]$ instead. All lists consist of original indices, so a \YES{} answer on a restriction is a \YES{} answer for $I$. The running time is $V\poly(|I|)$, using $\log V\le n$ for the bit lengths.
\end{proof}

Only the single list containing $\cC^\star$ matters for completeness. We never need the other optima, or the multiplicity with which optima appear in different lists.

\subsection{Fixed width}

For fixed width, a suitable choice of $\ell$ gives the following clean form of \cref{thm:sparsifier}. It is the version stated in \cref{thm:sparsifier-informal}. The proofs in \cref{sec:fixed,sec:sublog,sec:log} apply \cref{thm:sparsifier} directly, with other choices of $\ell$.

\begin{corollary}[Fixed-width sparsifier]\label{cor:fixedsparse}
For every fixed $k$ and $\varepsilon>0$ there is a deterministic algorithm that runs in time $2^{\varepsilon n}\poly(|I|)$ and outputs subfamilies $\cL_1,\ldots,\cL_N$ of $\cF$ with $N\le 2^{\varepsilon n}$ and $\abs{\cL_j}\le C_{k,\varepsilon}\,n$, such that $I$ is a \YES{} instance if and only if $(U,\cL_j,t)$ is a \YES{} instance for some $j$. If $I$ is a \YES{} instance, then some $\cL_j$ contains a minimum set cover of $I$.
\end{corollary}

\begin{proof}
Choose a constant $\theta\in(0,1/2)$ with $H(\theta)<\varepsilon$ and take $\ell=\floor{\theta n/k}$. For large $n$, the entropy bound gives $\log V\le H(\theta)n$ and $\log V/\ell=O_{k,\varepsilon}(1)$, so~\eqref{eq:menu} gives lists of size $O_{k,\varepsilon}(n)$. For the finitely many smaller $n$, compute a minimum cover by the subset dynamic program and output it as a single list if one exists.
\end{proof}

\section{Fixed width via sparse 3-SAT}\label{sec:fixed}

\begin{lemma}[CNF encoding]\label{lem:encode}
A \SC{} instance on $n$ elements with $m'$ sets of width at most $k$ can be transformed in polynomial time into a 3-CNF formula with $O(km'+n)$ variables and $O(km'+n)$ clauses that is satisfiable if and only if the instance is a \YES{} instance.
\end{lemma}

\begin{proof}
Cap the budget at $\min(t,m')$. Build a Boolean circuit with fan-in two, with one input $x_i$ for each set indicating whether $S_i$ is selected. For each element $u$, a binary OR tree over the inputs $x_i$ with $u\in S_i$ computes whether $u$ is covered. An empty OR is false. These trees use $O(km'+n)$ gates in total. For $m'\ge1$, a balanced tree of adders computes $\sum_ix_i$. After padding to a power of two, level $j$ has $O(m'/2^j)$ additions of $O(j)$-bit numbers, so the tree has $O(m')$ gates. If $m'=0$ the sum is zero. A comparator with the capped budget and an AND of all outputs complete the circuit, which has $O(km'+n)$ gates for $n\ge1$. The standard Tseitin transformation introduces one variable per gate and a constant number of clauses per gate, and requires the output to be true. For the empty universe we can output the empty formula.
\end{proof}

\begin{proposition}[Fixed width via 3-SAT]\label{prop:fixed-sat}
For each fixed $k$, Set Cover of width at most $k$ can be decided deterministically in time
\[
2^{O_k\bigl(n\log\log n/(\log n)^{1/(2k)}\bigr)}\poly(|I|).
\]
\end{proposition}

\begin{proof}
Fix $k\ge2$ (width $1$ is trivial). Let $g=L^{1/(2k)}$ and $\ell=\floor{n/g}$. For large $n$ we have $k\ell\le n/2$. Using $H(p)\le p\log(e/p)$ at $p=k\ell/n$ gives
\[
\log V\le k\ell\log\frac{en}{k\ell}=O_k\Bigl(\frac{n\log g}{g}\Bigr),
\qquad V^{1/\ell}=O_k(g^k).
\]
By~\eqref{eq:menu} each list has $O_k(ng^{k-1})$ sets. Encode it by \cref{lem:encode} and pad to $N'=\Theta_k(ng^{k-1})$ variables if needed. The formula has constant clause density and $\log N'=\Theta(L)$, so \cref{thm:sparse3sat} solves it in time
\[
2^{O_k(ng^{k-1}/\sqrt{L})}=2^{O_k(n/g)},
\]
using $g^k=\sqrt L$. Summing over at most $V$ lists and including sparsification gives the claimed bound since $\log g=(\log L)/(2k)$.
\end{proof}

\section{Sublogarithmic width via the ownership polynomial}\label{sec:sublog}

When $k$ grows with $n$, a list of \cref{thm:sparsifier} can have $n^{1+o(1)}$ sets, and the sparse 3-SAT bound applied to \cref{lem:encode} need not give subexponential time. The ownership polynomial uses one Boolean variable per element and records which set owns each element. It gives a subexponential bound at growing width and a sharper exponent at fixed width.

\subsection{The ownership polynomial}

The passage from a cover to a partition into portions of its sets is the standard reduction via downward closure~\cite[Theorem~4.11]{cygan}. We encode this choice in factored form. Let $(U,\cF,t)$ be an instance with $\abs{U}=n$. Use one variable $v_{u,S}$ per incidence and form the product
\begin{equation}\label{eq:ownership-product}
\Phi(v,y)=\prod_{S\in\cF}\Bigl(1+y\Bigl(\prod_{u\in S}(1+v_{u,S})-1\Bigr)\Bigr).
\end{equation}
An \emph{ownership assignment with $a$ owners} is a pair $(\cS,\pi)$ where $\cS\subseteq\cF$ has $a$ sets and $\pi:U\to\cS$ is surjective with $u\in\pi(u)$ for all $u$.

\begin{lemma}\label{lem:ownership}
Write $x^A=\prod_{u\in A}x_u$. After substituting $v_{u,S}=x_u$ in~\eqref{eq:ownership-product}, the coefficient of $y^ax^{U}$ counts ownership assignments with $a$ owners. The instance is \YES{} if and only if one of these counts with $a\le t$ is positive.
\end{lemma}

\begin{proof}
Each factor skips its set or selects a nonempty portion of it together with one factor of $y$. The coefficient of $x^{U}$ counts exactly the choices whose portions partition $U$, with each selected set owning its portion. Every cover yields such an assignment by choosing an owner for each element and discarding unused sets. The owners of any assignment form a cover.
\end{proof}

\paragraph{A Boolean sum.} For rational interpolation use the algebra $\cA=\Q[z,y]/(z^{n+1},y^{n+1})$ and compute
\[
Z=\sum_{x\in\{0,1\}^{U}}\;\prod_{u\in U}(2x_u-1)\,\Phi(v_{u,S}=zx_u,y).
\]
For each exponent $j\ge0$, $\sum_{b\in\{0,1\}}(2b-1)b^j$ is $1$ if $j>0$ and $0$ if $j=0$. Thus the signed sum keeps the monomials with full support, and the coefficient of $z^{n}$ keeps those of degree $n$. Together these select precisely $x^{U}$, so $\coef{z^{n}y^a}Z$ is the count in \cref{lem:ownership}. The relation $z^{n+1}=0$ bounds the incidence degree of the product of the set factors by $n$ because each selected incidence carries one $z$ (see \cref{rem:degree}). Each sign factor adds at most one to the degree.

\subsection{Heavy and light elements}\label{sec:residual}

The interpolation algorithms are applied to the lists of \cref{thm:sparsifier}. These are subfamilies of the input, so all their sets have size at most $k$. In the regimes we consider $k=O(\log n)$, so for large $n$ every set has size at most
\[
w=\ceil{\log^2(n+2)}.
\]
A family of $m$ such sets has at most $mw$ incidences. Call an element \emph{heavy} if its frequency exceeds
\[
\Delta=\ceil{\max(1,m/n)\log^4(n+2)}
\]
and \emph{light} otherwise. There are at most $mw/\Delta=O(n/\log^2n)$ heavy elements.

\subsection{Near-linear families}

\begin{lemma}[Near-linear families]\label{lem:linear}
\SC{} on instances with $m\le n^{1+o(1)}$ sets, each of size at most $w$, can be decided deterministically in time $2^{o(n)}\poly(|I|)$. If $m=O(n(\log n)^A)$ for a fixed $A\ge0$, the running time is
\[
2^{O_A\bigl(n(\log\log n)^2/\sqrt{\log n}\bigr)}\poly(|I|).
\]
\end{lemma}

\begin{proof}
In the definition of $Z$, sum over the $2^{o(n)}$ assignments to the heavy variables separately. Their sign factors become scalars, and their incidences still carry $z$.

Each remaining Boolean sum has $N=n-o(n)$ variables and $\log N=\Theta(\log n)$. The unary signs ensure $M\ge N$, the maximum scope size is at most $w$, and each variable occurs in at most $\Delta+1$ scopes, so the total scope length is at most $(\Delta+1)N$. We therefore apply \cref{thm:interp} and \cref{cor:interp-parameters} with $\Delta+1$ in place of $\Delta$. There are at most $m+n$ factors, including those whose scopes became empty. Here $\Delta+1=n^{o(1)}$, so $G=o(\log N)$ in \cref{cor:interp-parameters}. The incidence degree is at most $n+N=O(N)$. The corollary with $\beta=1$ bounds the work by $2^{o(n)}\poly(|I|)$ algebra operations and factor evaluations per sum.

If $m=O(nL^A)$, then $\Delta+w+2=L^{O_A(1)}$ and $G=O_A(\log L)$. Take $b=\floor{(\log L)/2}$ in \cref{cor:interp-parameters}. With $\lambda=\Theta(L)$ this gives $q=O_A(n\log L/\sqrt L)$. For $1\le q\le N/2$, the first factor in~\eqref{eq:interp-parameters} is at most $2^{q+NH(q/N)}$, which is $2^{O_A(n(\log L)^2/\sqrt L)}$. The first factor is $1$ for $q=0$. The other exponential factors contribute $2^{O(n/\sqrt L+n/L)}$, and the heavy assignments contribute $2^{O(n/L^2)}$.

Each factor is evaluated as a product of linear terms in the polynomial-dimensional algebra $\cA[\xi]/(\xi^{q+1})$. In products and sums before the final interpolation, coefficients have a common denominator dividing $((R-1)!\,Q!)^{n+N}$, since at most $n+N$ substituted incidences survive in a monomial. The row coefficients have polynomial bit length and the expanded products and sums have at most $2^{\poly(n,m)}$ terms, so the numerators have polynomial bit length as well. The remaining steps of the method, as outlined after \cref{thm:interp}, are the finite differences, which take integer combinations with binomial weights of polynomial bit length; the shared measurements, whose values are integers in $[-D,D]$; and sums over local Boolean assignments. Each intermediate value is therefore a sum of at most $2^{\poly(n,m)}$ terms. Each term is a product of at most $\poly(n,m)$ rational constants. These constants are row coefficients, measurement values and finite-difference weights, and they come from a set of polynomial size whose elements have polynomial bit length. Let $\Pi_0$ be the product of the denominators of all constants in that set. Then every intermediate value has a denominator dividing $\Pi_0^{\poly(n,m)}$, which has polynomial bit length. The numerators are bounded by $2^{\poly(n,m)}$ times the number of terms, so they also have polynomial bit length. Hence every algebra coefficient has polynomial bit length, and each algebra operation costs $\poly(|I|)$ bit operations. Rational Hermite interpolation then solves a polynomial-size system with polynomial bit cost. The coefficient test of \cref{lem:ownership} then decides the instance within the claimed running time.
\end{proof}

\subsection{Proofs of parts (i) and (ii)}

\begin{proof}[Proof of \cref{thm:main}\ref{it:fixed}]
For fixed $k$, take $\theta=1/\ceil{L}$ and $\ell=\floor{\theta n/k}$. Then $\log V\le H(\theta)n=O(n\log L/L)$ and
\[
V^{1/\ell}\le \left(\frac{en}{k\ell}\right)^k=O_k(L^k).
\]
By~\eqref{eq:menu} the lists have $O_k(nL^{k-1})$ sets each. The quantitative bound of \cref{lem:linear} therefore applies, and the cost of producing and processing all lists is $2^{O_k(n(\log L)^2/\sqrt L)}\poly(|I|)$.
\end{proof}

\begin{proof}[Proof of \cref{thm:main}\ref{it:little}]
Take $\theta=2^{-\floor{\sqrt{L/k}}}$ and $\ell=\floor{\theta n/k}$. Then $\theta\to0$, $\ell\sim\theta n/k\to\infty$ and $k\log(1/\theta)\le\sqrt{kL}=o(L)$. The entropy bound gives $\log V\le H(\theta)n=o(n)$ and $\log V/\ell=O(k(1+\log(1/\theta)))=o(L)$. By \cref{thm:sparsifier} there are $2^{o(n)}$ lists of at most $n^{1+o(1)}$ sets each, computed in $2^{o(n)}\poly(|I|)$ time. Their sets have size at most $k\le w$, so \cref{lem:linear} applies to each list.
\end{proof}

\section{A fixed saving at logarithmic width}\label{sec:log}

For constant $\theta$ and $k\le c\log n$, the lists of \cref{thm:sparsifier} have at most $n^{s+o(1)}$ sets for a constant $s>1$. This section gives an algorithm for these lists and accounts for the cost of solving all of them. Define, for $s>0$ and $0<\rho<1/2$,
\[
\gamma(\rho)=\frac{1+H(\rho)}{2},\qquad
\chi(\rho)=\frac32+\frac12H\Bigl(\frac12-\rho\Bigr),\qquad
\kappa(s,\rho)=\frac{s}{2}\,\chi(\rho)=s\Bigl(\frac34+\frac14H\Bigl(\frac12-\rho\Bigr)\Bigr).
\]

\begin{proposition}[Polynomial-size families]\label{prop:binary}
Let $1<s<4/3$ and $0<\rho<1/2$ be constants with $\kappa(s,\rho)<1$. Then \SC{} on instances with $m\le n^{s+o(1)}$ sets, each of size at most $w$, and with arbitrary budget, has a randomized algorithm with one-sided error running in time $2^{(\gamma(\rho)+o(1))n}\poly(|I|)$. Moreover, for every $s\in(1,4/3)$ there is a $\rho\in(0,1/2)$ with $\kappa(s,\rho)<1$.
\end{proposition}

The last claim holds because $\kappa(s,\rho)\to3s/4<1$ as $\rho\to1/2$. Conversely, $\chi(\rho)\ge3/2$ gives $\kappa(s,\rho)\ge3s/4$, so the condition $\kappa(s,\rho)<1$ already forces $s<4/3$; we state the range of $s$ only for clarity. The rest of this section proves \cref{prop:binary} and then derives \cref{thm:main}\ref{it:log}.

\paragraph{Overview.} Random incidence tags let us test the ownership coefficient over a field of characteristic two. Bit $j$ of a label splits the elements and sets into two groups. At interpolation node $\beta_j$, each set reads its own half and $o(n)$ shared forms. In its Taylor expansion at that node, each direct occurrence from the opposite half carries a factor of the Taylor variable. A degree bound lets us tabulate the square-free coefficients of each group using only small subsets of the opposite half. Pairing complementary subsets yields the Taylor coefficients, and interpolation recovers the answer at $T=0$.

\subsection{Preprocessing}

Let $(U,\cF,t)$ be the input instance, with $\abs{U}=n$. Write $U_H,U_L$ for the heavy and light elements of \cref{sec:residual}, with the same thresholds $w$ and $\Delta$. Their sizes satisfy $n_H=o(n)$ and $n_L=n-o(n)$.

\subsection{The tagged ownership polynomial}

Let $\F$ have characteristic two and $8n<\abs{\F}\le16n$. Construct it by testing the $O(n)$ binary polynomials of degree $\ceil{\log(8n+1)}$ for irreducibility. Give each incidence an independent uniform tag $\omega_{u,S}\in\F$. In~\eqref{eq:ownership-product} substitute $v_{u,S}=\omega_{u,S}x_u$ for light elements and $v_{u,S}=\omega_{u,S}Y_u$ for heavy elements, with $Y_u^2=0$. Call the result $\Phi_\omega$ and let $\zeta_a=\coef{y^ax^{U_L}Y^{U_H}}\Phi_\omega$.

\begin{claim}\label{cl:tags}
As a polynomial in the tags, $\zeta_a=\sum_{(\cS,\pi)}\prod_{u\in U}\omega_{u,\pi(u)}$, where the sum is over ownership assignments with $a$ owners. Distinct assignments give distinct monomials. Hence $\zeta_a$ is a nonzero polynomial of degree $n$ if and only if an ownership assignment with $a$ owners exists.
\end{claim}

\begin{proof}
By \cref{lem:ownership}, the full square-free monomial keeps exactly the ownership assignments. The tags record the owner of every element, so each assignment contributes a distinct monomial with coefficient $1$.
\end{proof}

\subsection{Labels and filters}

Let
\[
Q=\floor{(s/2)\log n},\qquad K=2^Q,\qquad R=\ceil{\rho Q},
\]
and choose distinct nonzero interpolation nodes $\beta_1,\ldots,\beta_Q\in\F$.

\paragraph{Element labels.} Sort the light elements by decreasing frequency and give the element of rank $i$ the label $a(u)\in\{0,1\}^Q$ equal to the binary representation of $i\bmod K$. For $j\in[Q]$ and $g\in\{0,1\}$ let $U_{j,g}=\{u\in U_L:a(u)_j=g\}$. Each label is used $\floor{n_L/K}$ or $\ceil{n_L/K}$ times, so
\begin{equation}\label{eq:halves}
\Bigl|\abs{U_{j,g}}-\frac{n_L}{2}\Bigr|\le K=o(n),
\end{equation}
since $K\le n^{s/2}$ and $s<2$. Pad the last block of $K$ sorted frequencies with zeros. The total frequencies for any two labels differ by at most the sum of the ranges of the blocks, which is at most $\Delta$ by the sorted order. Thus each label has total frequency at most $\norm{\cF}/K+\Delta$.

\paragraph{Set labels and cells.} Give each set $S$ an independent uniform label $d(S)\in\{0,1\}^Q$ and put each light incidence $(u,S)$ in the cell $(a(u),d(S))$. The load $B$ of one cell is a sum of independent contributions in $[0,w]$ with mean at most $B_0=(\norm{\cF}/K+\Delta)/K$. By convexity, $e^{x/w}\le1+(e-1)x/w$ for $x\in[0,w]$. Independence then gives $\Ex e^{B/w}\le e^{(e-1)B_0/w}$. Thus the probability that the load exceeds
\[
\Lambda=\ceil{2B_0+4w\ceil{\log n}}=n^{o(1)}
\]
is at most $n^{-4}$ by Markov's inequality. Here $\norm{\cF}\le n^{s+o(1)}$, $K^2\ge n^s/4$ and $\Delta/K\le n^{s/2-1+o(1)}$. Reject the trial if any load exceeds $\Lambda$, which occurs with probability $o(1)$ by a union bound. Otherwise distribute the incidences in each cell among $\Lambda$ copies of the grid, one per copy. The vector $X^{(p)}$ holds $x_u$ at each cell occupied by an incidence $(u,S)$ in copy $p$ and $0$ at empty cells. A cell $(a,d)$ is \emph{typical} if $\abs{\dist(a,d)-Q/2}\le Q^{2/3}$, where $\dist$ is Hamming distance, and an incidence is typical if its cell is.

\paragraph{Filters.} Multiply the light incidence term $\omega_{u,S}x_u$ by the following counters before deforming the variables.
\begin{itemize}
\item a variable $\eta$ marks every selected \emph{atypical} light incidence, and we keep only $\eta$-degrees at most $\nu=\ceil{n/Q^{1/3}}$ (i.e., we work modulo $\eta^{\nu+1}$ and sum the coefficients of $\eta^0,\ldots,\eta^\nu$);
\item a variable $\mu_j$, for $j\in[Q]$, marks every selected light incidence $(u,S)$ with $d(S)_j=1$. Retain the exponent vectors $\sigma\in\N^Q$, called \emph{signatures}, with $\abs{\sigma_j-n_L/2}\le E_n$ for all $j$, where $E_n=\ceil{n/\log(n+2)}$.
\end{itemize}
For each $a\le t$ and each retained signature $\sigma$, let $\zeta_{a,\sigma}$ be the filtered version of $\zeta_a$. The counters multiply the work by $n^{O(Q)}=2^{O(\log^2n)}$.

\begin{lemma}[A fixed witness survives]\label{lem:survive}
Fix an ownership assignment $\pi$ of the instance. With probability $1-o(1)$ over the set labels, all loads are at most $\Lambda$, at most $\nu$ of the light incidences $(u,\pi(u))$ are atypical, and the signature $\sigma(\pi)$, with $\sigma(\pi)_j=\abs{\{u\in U_L:d(\pi(u))_j=1\}}$, is retained.
\end{lemma}

\begin{proof}
For a light element $u$, the distance $\dist(a(u),d(\pi(u)))$ is distributed as $\Bin(Q,1/2)$. Hoeffding and then Markov bound the probability of more than $\nu$ atypical witness incidences by $2n_Le^{-2Q^{1/3}}/\nu=o(1)$. If $n_S$ counts the light elements owned by $S$, then $\sigma(\pi)_j=\sum_Sn_Sd(S)_j$ has independent summands, mean $n_L/2$ and $\sum_Sn_S^2\le wn_L$. Hoeffding gives a failure probability at most $2\exp(-2E_n^2/(wn_L))$ per node. A union bound over the nodes and the load event proves the claim.
\end{proof}

\subsection{Shared linear forms}

We adapt the swap grid and the polynomial row construction from OpenAI's rational interpolation method~\cite{oai}. In characteristic two, adding the identity to each swap gives a square-zero operator, which we use to bound the rank of the remainder on typical cells.

Let $\cG=\{0,1\}^Q\times\{0,1\}^Q$ be the set of cells and work in $\F^{\cG}$. For $j\in[Q]$ let $\Pi_j$ be the permutation matrix that swaps the two bits at position $j$ of a cell, i.e.\ $(a,d)\mapsto(a',d')$ with $a'_j=d_j$, $d'_j=a_j$ and all other bits unchanged. The $\Pi_j$ commute. Let
\[
N_j=I+\Pi_j,\qquad \Pi_*=\prod_{j=1}^{Q}\Pi_j,\qquad
M_{<R}=\Pi_*\sum_{A\subseteq[Q],\,\abs{A}<R}\;\prod_{j\in A}N_j.
\]
For a set $E\subseteq[Q]$ and bits $b\in\{0,1\}^{[Q]\setminus E}$, the \emph{block} $\cG_{E,b}$ consists of the cells $(a,d)$ with $\{j:a_j\ne d_j\}=E$ and $a_j=d_j=b_j$ for $j\notin E$.

\begin{lemma}[Structure of $M_{<R}$]\label{lem:matrix}
\leavevmode
\begin{enumerate}[label=\textup{(\alph*)}]
\item $I-M_{<R}=\Pi_*\sum_{\abs{A}\ge R}\prod_{j\in A}N_j$.
\item If $M_{<R}[(a,d),(a',d')]\ne0$, then $\dist(d,a')<R$.
\item $M_{<R}$ and $\Pi_*$ map each block to itself. In particular the typical cells form a union of blocks.
\end{enumerate}
\end{lemma}

\begin{proof}
(a) Expand $\Pi_*=\prod_j(I+N_j)$ and left-multiply by $\Pi_*$, using $\Pi_*^2=I$. Subtracting $M_{<R}$ leaves the terms with $\abs{A}\ge R$.

(b) Expand $N_j=I+\Pi_j$ in $M_{<R}$. Each resulting permutation swaps all but fewer than $R$ positions, since $\Pi_* \prod_{j\in B}\Pi_j=\prod_{j\notin B}\Pi_j$. When the permutation carries $(a',d')$ to $(a,d)$, every swapped position has $d_j=a'_j$.

(c) Swapping $a_j$ and $d_j$ preserves whether they are equal, and preserves their common value if they are equal.
\end{proof}

\begin{lemma}[Rank bound]\label{lem:rank}
Let $\cT\subseteq\cG$ be the set of typical cells. Then
\[
\rank\bigl((I-M_{<R})|_{\cT}\bigr)\le\sum_{\substack{h\text{ typical}\\h\ge R}}\binom{Q}{h}2^{Q-h}\cdot2\sum_{i=0}^{\floor{(h-R)/2}}\binom{h}{i}\le2^{(\chi(\rho)+o(1))Q}.
\]
\end{lemma}

\begin{proof}
In a block $\cG_{E,b}$, put $h=\abs{E}$. For $j\notin E$, $N_j=0$. At each $j\in E$, use the basis $(e_{01},e_{01}+e_{10})$, where $N_j$ sends the first vector to the second and the second to zero. Grade a basis tensor by the number of positions using the second vector. Then $X=\sum_{\abs{A}\ge R}\prod_{j\in A}N_j$ raises the grade by at least $R$, and it vanishes if $h<R$.

For $h\ge R$, split the domain at grade $j_0=\floor{(h-R)/2}$. The low grades have dimension $\sum_{i\le j_0}\binom{h}{i}$, and the high grades map into grades at least $j_0+R+1$, whose dimension is at most the same sum. Multiplication by $\Pi_*$ preserves rank. There are $\binom{Q}{h}2^{Q-h}$ such blocks, giving the first inequality. For typical $h$, use $h=Q/2+o(Q)$ and $j_0/h=1/2-\rho+o(1)$ in the entropy bound. Each summand is at most $2^{(\chi(\rho)+o(1))Q}$, and summing over $h$ preserves the exponent.
\end{proof}

\paragraph{Deformed incidence rows.} Let $T$ be a new variable. For a typical cell $c=(a,d)$ in copy $p$ define the linear form
\[
\phi_c(T)=e_c^{\top}(I-M_{<R})X^{(p)}+\sum_{c'=(a',d')}M_{<R}[c,c']\,X^{(p)}_{c'}\prod_{j:\,d_j\ne a'_j}\Bigl(1-\frac{T}{\beta_j}\Bigr).
\]
For an atypical incidence $(u,S)$ define $\phi_{u,S}(T)=x_u\prod_{j:\,d(S)_j\ne a(u)_j}(1-T/\beta_j)$.

\begin{lemma}[Properties of the rows]\label{lem:rows}
Let $c=(a,d)$ be the cell of a light incidence $(u,S)$, so that $d=d(S)$, and let $\phi$ be its row.
\begin{enumerate}[label=\textup{(\alph*)}]
\item $\phi(0)=x_u$.
\item $\deg_T\phi\le R-1$ if $(u,S)$ is typical, and $\deg_T\phi\le Q$ otherwise.
\item At $T=\beta_j+\xi$, put $g=d(S)_j$. Apart from the shared form $e_c^\top(I-M_{<R})X^{(p)}$ for a typical incidence, every term involving $x_v$ with $v\in U_{j,1-g}$ has a factor of $\xi$.
\item For each node $j$ there are linear forms $L_1,\ldots,L_{r_*}$, each supported either on $U_{j,0}$ or on $U_{j,1}$, such that every $e_c^\top(I-M_{<R})X^{(p)}$ with $c$ typical is a linear combination of them, and
\begin{equation}\label{eq:forms}
r_*\le2\Lambda\cdot2^{(\chi(\rho)+o(1))Q}=n^{\kappa(s,\rho)+o(1)}=o(n).
\end{equation}
\end{enumerate}
All rows and forms can be computed in polynomial time.
\end{lemma}

\begin{proof}
(a) At $T=0$ all products of node factors equal $1$, so the two matrix terms add up to $X^{(p)}_c=x_u$. An atypical row also gives $x_u$. (b) follows from \cref{lem:matrix}(b) for typical cells and the product definition otherwise. (c) A term from the opposite half has $d_j\ne a'_j$, or $d(S)_j\ne a(u)_j$ for an atypical row. Its node factor is $1-(\beta_j+\xi)/\beta_j=-\xi/\beta_j$.

For (d), take a row basis of $(I-M_{<R})|_\cT$ for each copy and split each form into its two half-supported parts. The rank bound of \cref{lem:rank} gives~\eqref{eq:forms} since $Q\le (s/2)\log n$ and $\Lambda=n^{o(1)}$. The matrices have $4^Q\le n^s$ rows, so constructing them and taking row bases costs polynomial time.
\end{proof}

\subsection{Interpolation in \texorpdfstring{$T$}{T}}

In the tagged product $\Phi_\omega$ with counters, replace each light variable $x_u$ in the factor of $S$ by the row of $(u,S)$. For $a\le t$ and a retained signature $\sigma$, let $P_{a,\sigma}(T)$ be the coefficient of $y^a\mu^\sigma x^{U_L}Y^{U_H}$ summed over $\eta$-degrees $0,\ldots,\nu$. By \cref{lem:rows}(a), $P_{a,\sigma}(0)=\zeta_{a,\sigma}$.

Each selected light incidence supplies one linear form in $x$. Thus a term contributing to $x^{U_L}$ uses exactly $n_L$ light incidences, and the $\eta$-counter caps the atypical ones at $\nu$. By \cref{lem:rows}(b),
\[
\deg P_{a,\sigma}\le D_0=n_L(R-1)+\nu Q.
\]
Let
\[
q=\floor{D_0/Q}=\rho n_L+O(n_L/Q+\nu)=\rho n_L+o(n).
\]
The ideals $((T-\beta_j)^{q+1})$, $j\in[Q]$, are pairwise coprime and $Q(q+1)>D_0$, so by the Chinese remainder theorem (Hermite interpolation) the $Q$ \emph{jets} $P_{a,\sigma}(\beta_j+\xi)\bmod\xi^{q+1}$ determine $P_{a,\sigma}$ and hence $P_{a,\sigma}(0)$. Since we use a formal Taylor variable $\xi$, this works in characteristic two.

\subsection{Taylor coefficients at one node}\label{sec:jet-cost}

Fix a node $j$, write $U_0=U_{j,0}$ and $U_1=U_{j,1}$, and say that a set $S$ is in \emph{group} $g=d(S)_j$.

\paragraph{Shared forms.} Keep the light variables $x_u$ as ordinary polynomial variables in the group products and their evaluations. Represent each shared form $L_i$ by a formal variable $W_i$ and impose $W_i^2=0$. This relation is valid for computing the target coefficient: in characteristic two, $L_i(x)^2$ is a linear combination of $x_u^2$, so every monomial divisible by $W_i^2$ would vanish upon restoring the forms and extracting the square-free coefficient of $x^{U_L}$.

\paragraph{Degree in the opposite half.} Expand rows at $T=\beta_j+\xi$. In the factors of group $g$, multiply each term involving $x_u$ with $u\in U_{1-g}$ by a counter $o_g$. The shared forms still use $W_i$. Write $b_g$ for the exponent of $o_g$. By \cref{lem:rows}(c) each marked term has a factor of $\xi$, so modulo $\xi^{q+1}$ we have $b_0+b_1\le q$.

\begin{lemma}[Degree balance]\label{lem:balance}
For a retained signature, every term that contributes to $x^{U_L}$ after restoring the forms satisfies $\abs{b_0-b_1}\le E_n+K+r_*$.
\end{lemma}

\begin{proof}
There are $n_L-\sigma_j$ selected light incidences in group $0$, since a contributing term uses $n_L$ light incidences in total. Let $h_{g\to 1-g}$ count the shared variables selected in group $g$ whose forms are supported on $U_{1-g}$. The degree in $U_0$ satisfies the identity
\[
\abs{U_0}=n_L-\sigma_j-b_0+b_1-h_{0\to1}+h_{1\to0}.
\]
The signature filter and~\eqref{eq:halves} give $\abs{(n_L-\sigma_j)-\abs{U_0}}\le E_n+K$. Also $h_{0\to1}+h_{1\to0}\le r_*$ because each $W_i$ is used at most once. These two bounds give the claim.
\end{proof}

Hence we can truncate the $o_g$-degree of each group product at
\[
J=\ceil{\frac{q+E_n+K+r_*}{2}}=\frac{\rho n_L}{2}+o(n).
\]

\paragraph{Pairing square-free coefficients.} Fix disjoint sets of shared indices $\cI_0,\cI_1\subseteq[r_*]$, one for each group product. A shared index can occur in at most one group because $W_i^2=0$. In group $g$, take the coefficient of $\prod_{i\in\cI_g}W_i$ in the group product. Sum the retained coefficients of $o_g^0,\ldots,o_g^J$ and multiply by all the restored forms from $\cI_0\cup\cI_1$ supported on $U_g$. Call the resulting polynomial $\Psi_g(x)$. It has degree at most $J$ in $x_{U_{1-g}}$, since the restored forms in it use only $U_g$.

We need the square-free coefficients $C_g[A]=\coef{x^A}\Psi_g$ for the index sets $A\in\cD_g=\{A\subseteq U_L:\abs{A\cap U_{1-g}}\le J\}$. With a degree marker $\lambda$,
\begin{equation}\label{eq:squarefree}
C_g[A]=\coef{\lambda^{\abs{A}}}\sum_{B\subseteq A}(-1)^{\abs{A\setminus B}}\Psi_g(\lambda\one_B).
\end{equation}
The signed sum keeps precisely the monomials with support $A$, and among them only $x^A$ has degree $\abs{A}$.

The family $\cD_g$ is closed under subsets, so evaluate $\Psi_g(\lambda\one_B)$ for $B\in\cD_g$ and do one subset M\"obius transform. For each $u\in U_L$, subtract the entry at $A\setminus\{u\}$ from that at each $A\ni u$ to obtain the signed sums in~\eqref{eq:squarefree}. This takes $O(n_L\abs{\cD_g})$ operations on polynomial entries. The contribution to the desired coefficient of $x^{U_L}$ is then
\[
\sum_{\substack{A\in\cD_0\\ U_L\setminus A\in\cD_1}} C_0[A]\,C_1[U_L\setminus A].
\]
Sum over the choices of $\cI_0,\cI_1$ and read off the coefficients in $y,\mu,\eta,Y$ to obtain the jets in $\xi$.

\paragraph{Algorithm at one node.}
\begin{enumerate}
\item Expand the rows in $\xi$, replace the shared forms by the $W_i$, and mark the direct terms from each opposite half with $o_g$.
\item For each disjoint pair $(\cI_0,\cI_1)$, evaluate $\Psi_g(\lambda\one_B)$ for $g\in\{0,1\}$ and $B\in\cD_g$. Apply the subset transform and read off the coefficients $C_g[A]$.
\item Pair complementary subsets in the two tables, sum over the disjoint pairs, and extract the coefficients that define $P_{a,\sigma}(\beta_j+\xi)$ modulo $\xi^{q+1}$.
\end{enumerate}

\paragraph{Coefficient ring.} For the evaluations use the ring
\[
\cA_j=\F[\lambda,\xi,y,\eta,\mu_1,\ldots,\mu_Q,(Y_u)_{u\in U_H}]
\big/\bigl(\lambda^{n_L+1},\xi^{q+1},y^{t+1},\eta^{\nu+1},
(\mu_i^{n_L+1})_{i\in[Q]},(Y_u^2)_{u\in U_H}\bigr).
\]
During each group product, adjoin $o_g,W_1,\ldots,W_{r_*}$ with $o_g^{J+1}=W_i^2=0$. After extracting the prescribed $W$-coefficient, sum the retained $o_g$-coefficients in $\cA_j$. All the degree cutoffs are valid because degrees only increase in products. In particular, terms of $\lambda$-degree above $n_L$ cannot survive extraction in~\eqref{eq:squarefree}, and terms of $\mu_i$-degree above $n_L$ use more light incidences than can contribute to $x^{U_L}$.

\paragraph{Cost.} By~\eqref{eq:halves}, $J/\abs{U_{1-g}}=\rho+o(1)<1/2$, so
\[
\abs{\cD_g}=2^{\abs{U_g}}\binom{\abs{U_{1-g}}}{\le J}\le2^{\gamma(\rho)n_L+o(n)}.
\]
Pairing coefficients takes one table scan. Direct coefficient multiplication in the displayed rings costs $2^{O(r_*+n_H)}n^{O(Q)}$ field operations per multiplication. Thus all overhead, including $3^{r_*}$ shared-index choices and $Q$ nodes, is $2^{o(n)}$. The field elements have $O(\log n)$ bits. Processing one node and one disjoint pair at a time uses $2^{(\gamma(\rho)+o(1))n}\poly(|I|)$ bits of space for the tables and interpolation data.

\subsection{Correctness and running time}

\begin{proof}[Proof of \cref{prop:binary}]
Accept if any $P_{a,\sigma}(0)=\zeta_{a,\sigma}$ is nonzero with $a\le t$. A \NO{} instance has no ownership assignment with at most $t$ owners, so all these coefficients are identically zero by \cref{cl:tags}.

For a \YES{} instance fix an ownership assignment $\pi$ with $a\le t$ owners. \Cref{lem:survive} keeps the monomial of $\pi$ in $\zeta_{a,\sigma(\pi)}$ with probability $1-o(1)$. This polynomial has distinct tag monomials and degree $n$. The independent tags give a nonzero value with probability at least $1-n/\abs{\F}\ge7/8$ by Schwartz--Zippel. Thus the success probability is at least $7/8-o(1)\ge2/3$ for large $n$. Smaller instances can be solved by dynamic programming.

By \cref{sec:jet-cost} the jets cost at most $2^{(\gamma(\rho)+o(1))n}\poly(|I|)$, and the final interpolation takes polynomial time per coefficient.
\end{proof}

\subsection{Composing the two exponents: proof of part (iii)}

\begin{proof}[Proof of \cref{thm:main}\ref{it:log}]
Let $k\le cL$, fix a constant $\theta\in(0,1/2)$, and apply \cref{thm:sparsifier} with $\ell=\floor{\theta n/k}$. Then $\log V\le H(\theta)n$, and $\log V/\ell\le kH(\theta)/\theta+o(1)$ uniformly for $k=O(\log n)$. By~\eqref{eq:menu},
\begin{equation}\label{eq:compose}
\abs{\cL_j}\le n^{s+o(1)}\quad\text{with}\quad s=1+c\,\frac{H(\theta)}{\theta},\qquad \log N\le H(\theta)n.
\end{equation}
If $s<4/3$ and $\kappa(s,\rho)<1$, we run the algorithm of \cref{prop:binary} on every list, for a total time of $2^{(H(\theta)+\gamma(\rho)+o(1))n}\poly(|I|)$. A false positive is impossible on any list, and on a \YES{} instance the single list containing $\cC^\star$ suffices, so no union bound over the exponentially many lists is needed. The following parameters satisfy both conditions.
\begin{center}
\begin{tabular}{@{}cccccc@{}}
\toprule
$c$ & $\theta$ & $\rho$ & $s$ & $\kappa(s,\rho)$ & $H(\theta)+\gamma(\rho)$\\
\midrule
$0.0169$ & $0.0000629$ & $0.474$ & $1.2602470$ & $0.9999799$ & $0.999992910$\\
$1/64$ & $0.00005$ & $0.47$ & $1.2457871$ & $0.9948830$ & $0.999487313$\\
\bottomrule
\end{tabular}
\end{center}
The entries are rounded, but both inequalities hold with strict slack for the exact values. The first row gives exponent below $0.999993$, and the second below $0.99949$.
\end{proof}

For example, the first row guarantees the saving $\delta=0.000006$ for all large $n$.

\begin{remark}[Numerical boundary of the sufficient conditions]\label{rem:limit}
The rank condition $\kappa<1$ gives $c<(2/\chi(\rho)-1)\theta/H(\theta)$ by~\eqref{eq:compose}. The ratio $\theta/H(\theta)$ increases with $\theta$, so for fixed $\rho$ the largest limiting choice allowed by the exponent condition is the solution of $H(\theta)=1-\gamma(\rho)$ in $(0,1/2)$. Solving for $\theta$ by bisection and numerically optimizing the resulting expression over $\rho$ gives an estimated boundary $c\approx0.0169144$ near $\rho=0.47407$.
\end{remark}

\section{Extension to Set Partitioning}\label{sec:partitioning}

In budgeted \textsc{Set Partitioning}, the selected sets must be pairwise disjoint and have union $U$. As in \SC{}, at most $t$ sets may be selected.

\begin{corollary}\label{cor:partitioning}
All three running-time bounds in \cref{thm:main} hold for budgeted \textup{\textsc{Set Partitioning}}. Parts \ref{it:fixed} and \ref{it:little} are deterministic, and part \ref{it:log} has one-sided error.
\end{corollary}

\begin{proof}
The empty universe is a \YES{} instance. For a nonempty universe, discard empty input sets, reject if any element appears in no set, and use the costs of \cref{def:cost}. If $U$ can be partitioned, let $P^\star$ be its unique cheapest partition. Any subfamily $P\subseteq P^\star$ is the unique cheapest partition of $S_P$: a cheaper partition of $S_P$ would be disjoint from the sets in $P^\star\setminus P$, and substitution would lower the cost of $P^\star$.

For small subsets $X$, compute their cheapest partitions by \eqref{eq:rec} with candidates restricted to $i$ such that $u\in S_i\subseteq X$. Give an impossible state cost $+\infty$. Under this restriction, a partition of $X\setminus S_i$ extends to a partition of $X$ by adjoining $i$, so the recurrence and its running time remain valid. Build the hypergraph from the feasible small states whose cheapest partitions use exactly $\ell$ sets. Every $\ell$-subset of $P^\star$ is an edge, and $\abs{P^\star}\ge\ceil{n/k}$. The argument of \cref{thm:sparsifier} gives the same bounds in \eqref{eq:menu}. Any partition found in an output list uses original sets. If the hypergraph is empty, no partition exists.

For the sparse 3-SAT route of \cref{sec:fixed}, require exactly one selected set at each element. Scanning the incident indicators and tracking whether at least one and at least two have appeared uses a constant number of gates per incidence. Thus the encoding still has size $O(km'+n)$.

For both interpolation routes, replace \eqref{eq:ownership-product} by
\[
\Phi_{\mathrm{part}}(v,y)=
\prod_{S\in\cF}\left(1+y\prod_{u\in S}v_{u,S}\right).
\]
A selected factor contributes all its incidences, so the full square-free coefficient at $y^a$ counts partitions using $a$ sets. The degree and scope bounds in \cref{sec:sublog} still apply. In \cref{sec:log}, each partition assigns every element to its unique selected set. The tagged full square-free coefficients therefore contain distinct witness monomials, and a fixed witness satisfies the same label, filter, and degree bounds. Each chosen light incidence still contributes one deformed linear form. The sparsifier parameters and all interpolation cost estimates now give the bounds of \cref{thm:main} for the partitioning problem.
\end{proof}

\section{Discussion}\label{sec:discussion}

\subsection{Comparison with SAT}\label{sec:sat}

In this subsection $n$ counts elements for \SC{} and variables for SAT. The width of a CNF formula is its maximum clause length. The table gives sufficient width conditions for running time $2^{o(n)}\poly(|I|)$ with arbitrary clause or set counts, including the time to read and normalize the explicitly listed input $I$.

\begin{center}\small
\begin{tabularx}{\linewidth}{@{}>{\raggedright\arraybackslash}X l >{\raggedright\arraybackslash}X@{}}
\toprule
\textbf{Algorithm} & \textbf{Width for subexponential time} & \textbf{Remarks}\\
\midrule
Anthropic~\cite{anth}, exact \#SAT & $k=o\bigl((\log n)^{1/4}/\sqrt{\log\log n}\bigr)$ & Stated uniform bound in the number of variables.\\
OpenAI~\cite{oai}, exact \#SAT & $k=o\bigl((\log n)^{1/4}\bigr)$ & Derived in \cref{app:sat}, with the original sparsifier.\\
OpenAI~\cite{oai} with disjoint Calabro sparsification & $k=o\bigl((\log n/\log\log n)^{1/3}\bigr)$ & Derived in \cref{app:sat}. A small constant times $(\log n/\log\log n)^{1/3}$ still gives a fixed saving.\\
\Cref{thm:main}, \SC{} decision & $k=o(\log n)$ & One-sided fixed saving also at $k\le0.0169\log n$.\\
\bottomrule
\end{tabularx}
\end{center}

OpenAI~\cite{oai} state the bound $(n+m)^{O_k(1)}2^{O_k(n\log\log n/\sqrt{\log n})}$ for fixed $k$ and $m$ clauses, and the exponent $O_{k,\alpha}(n/\sqrt{\log n})$ when $m\le\alpha n$ for a constant $\alpha$.

Anthropic~\cite{anth} give the exponent
\[
O\Bigl(\min\Bigl\{\frac{k^2n\log\log n}{\sqrt{\log n}},\;\frac{km}{\sqrt{\log m}}\Bigr\}\Bigr)
\]
with an absolute constant. The middle rows of the table are obtained by choosing the parameters of the rational interpolation as functions of $k$; see \cref{app:sat}. At $k=\ceil{(\log n)^{1/4}}$ the combination with Calabro's sparsifier still gives subexponential exact counting. At $k=\floor{\sqrt{\log n}}$ the \SC{} bound is still subexponential, while none of the arbitrary-density SAT bounds above certifies even a fixed saving. Refinements by Vandebroek~\cite{vand} (fixed $k$, improved dependence on clause density) and Majdoddin~\cite{majd} (finite crossover for \#3-SAT) concern different parameters.

\paragraph{Incidence degree in rational interpolation.} The ownership polynomial marks each element's assigned incidence and can be truncated at degree $n$. In OpenAI's rational interpolation for SAT~\cite{oai}, the rational lift of $O(n)$ parity tests of degree at most $k$ has an incidence-degree bound of $O(kn)$. The interpolation uses the degree before incidences of the same variable are identified, so Boolean multilinearization does not reduce this bound. The SAT algorithms in the table compute the exact number of satisfying assignments.

\paragraph{How far a reverse transfer goes.} The standard reduction from SAT to \SC{} uses two truth-value sets per variable, one private marker element per variable, one marker element per clause, and budget $n$. The clause width bounds the frequency of a clause marker, and a set has size one plus the number of occurrences of its literal. The new universe has $n+m$ elements, so for dense formulas the exponent in $n$ is lost. A transfer along these lines would need an encoding of dense SAT that also controls the universe size and the set sizes, or a polynomial of low incidence degree with manageable scopes; the ownership argument supplies the latter for \SC{}. When $m=O(n)$, CNF-SAT of arbitrary width admits subexponential exact counting by width reduction (\cref{app:sat}).

\paragraph{Parity of all covers.} Cygan et al.'s Flip Theorem~\cite[Theorem~4.3]{cygan} identifies the parity of the number of all set covers with the parity of the number of all hitting sets. By inclusion--exclusion, the number of indexed subfamilies of $\cF$ that cover $U$ is
\[
\sum_{X\subseteq U}(-1)^{\abs{X}}\,2^{\abs{\{i\in[m]:\,S_i\cap X=\emptyset\}}}.
\]
Modulo two, the surviving terms are indexed by hitting sets. These are the satisfying assignments of $\bigwedge_{i\in[m]}\bigvee_{u\in S_i}x_u$, a monotone CNF on $n$ variables of width $k$. Thus \cref{app:sat} gives subexponential time for parity of all covers when $k=o((\log n/\log\log n)^{1/3})$ and a fixed saving for small constant multiples of that scale. Ownership counts can differ. The sets $\{1,2\}$ and $\{2,3\}$ give one cover of $[3]$ and two ownership assignments because either set can own element $2$.

\subsection{Open problems}\label{sec:open}

\begin{itemize}
\item For every constant $C>0$, is there a fixed saving $\delta\in(0,1)$ for \SC{} of width at most $\floor{C\delta^{-1}\log n}$? This is the negation of \LogSeCoCo{} (\cref{rem:quantifiers}).
\item Is there a fixed saving for width $k\le(\log n)/32$? The numerical estimate in \cref{rem:limit} suggests that this would take a stronger analysis or a different algorithm.
\item Is there a fixed saving for \SC{} of unrestricted width?
\item Can Subset Sum be solved in time $T^{1-\delta}\poly(p,\log T)$? By \cref{app:subset}, this would refute \LogSeCoCo{}.
\item Is there a fixed saving for computing the parity of all set covers at widths of order $\log n$?
\end{itemize}

\appendix

\section{Clause width in the SAT algorithms}\label{app:sat}

This appendix derives the middle two rows of the table in \cref{sec:sat}. The input is a CNF formula on $n$ declared variables with arbitrarily many explicitly listed clauses of width at most $k$, and the output is the exact number of satisfying assignments. The named counting and sparsification results of~\cite{oai,anth,cal} are used as black boxes.

\paragraph{Disjoint sparsification.} Remove repeated clauses and tautologies, handle empty clauses, and keep track of free variables. The cases $k\le2$ are covered by the fixed-width bounds, so let $k\ge3$. Let $\sigma=1/\ceil{\sqrt L}$. A \emph{disjoint} sparsification produces leaves such that every satisfying assignment occurs in exactly one leaf. If every variable occurs in at most $f$ clauses of a leaf, the leaf has $m'\le nf$ clauses. Two constructions give different bounds on $f$.
\begin{itemize}
\item The partitioning appendix of~\cite{oai} sets $\Gamma=2(3^{k-1}-1)$ and $C_A=4\sum_{i=0}^{k-2}(3A)^i$, and chooses a power of two $A\ge\Gamma$ with $\Gamma\ceil{\log(4C_AA)}\le\sigma A$. A sufficiently large absolute power of $2^k/\sigma$ works, since $\log(C_AA)=O(k\log A)$. The bound $f\le4A^{k-1}$ gives $\log f=O(k^2+k\log L)$. The total sparsification cost is at most $(C_An+1)^2\,2^{\sigma n}n^{O(k)}$, including inspection of normalized clauses and their subclauses at each node.
\item Disjoint Calabro sparsification~\cite[Ch.~5]{cal}, with the disjoint branching modification of~\cite[Appendix~D]{anth}, gives $f\le2(8k/\sigma)^{3k}+2$ in time $2^{\sigma n}n^{O(k)}$. Thus $\log f=O(k\log L)$ for the polylogarithmic widths considered here.
\end{itemize}
In the regimes below, both constructions take subexponential time after the initial polynomial-time read of the formula.

\paragraph{Compression to parity tests.} In a leaf, represent each clause by its violation polynomial over $\F_2$, the product of at most $k$ affine literals; the common zeros are the satisfying assignments. The sparse-check and greedy-hash lemmas of~\cite{oai} reduce the count to at most $3n(2m')^{O(f^2\log^2(m'+2))}$ calls to a counter of common zeros, after $\exp(\poly(f,\log(m'+2)))$ preprocessing. Each call has at most $6n$ equations. Each equation is a parity of $O(f^2\log^3(m'+2))$ violation polynomials, so it has degree at most $k$ and scope size at most $w=O(kf^2\log^3(m'+2))$, and its expansion has at most $2^k$ terms per contributing clause. The construction uses the counts of intermediate systems adaptively to choose its next check; it does not assume that all intermediate zero sets agree with the original formula. Empty or constant systems are counted directly.

In the ranges below $f=n^{o(1)}$ and $2^k=n^{o(1)}$, so the preprocessing and the number of calls are $2^{n^{o(1)}}$, and each call has an explicit description of size $n^{1+o(1)}$. Add neutral unary scopes with constant factor one, so unused variables are counted as well. With $M$ the total scope size, sum over the assignments to variables in more than $\ceil{M/n}\ceil{\sqrt L}$ scopes. There are at most $n/\sqrt L$ such variables. Each of the $2^{o(n)}$ branches has $N=n-o(n)$ remaining variables, with total scope size at least $N$ from the neutral scopes. For the resulting incidence bound $\Delta$ and width $w$, the parameter $G$ of \cref{cor:interp-parameters} satisfies
\[
G=O(\log(f+2)+\log(k+2)+\log L).
\]

\paragraph{Interpolation order.} The exact lift of the parity equations in~\cite{oai}, at precision $p=n+1$ for $a\le6n$ equations, gives the incidence-degree bound $d\le k(a+2(p-1))\le8kn$. Its counting proposition gives the bit-operation bound~\eqref{eq:interp-cost} times a polynomial in the displayed parameters and in the explicit size of the equation list. Since this polynomial involves $k$ only through an absolute power, the parametrized form of \cref{thm:interp} is needed here.

Apply \cref{cor:interp-parameters} with $\beta=k$. Since $N=n-o(n)$, the counting time is subexponential whenever $k^2G=o(L)$. With the original sparsifier, $G=O(k^2+k\log L)$, so $k=o(L^{1/4})$ suffices. With the disjoint Calabro sparsifier, $G=O(k\log L)$, giving $k=o((L/\log L)^{1/3})$. Both bounds include all branches and counting calls.

With Calabro sparsification at $k=\ceil{L^{1/4}}$, choose $b=\floor{(\log L)/8}$ in~\eqref{eq:interp-parameters}. The bound $q/n=O(L^{-1/8}\log L)$ gives time $2^{O(n(\log L)^2/L^{1/8})}\poly(|I|)$.

\paragraph{A fixed saving on the cube-root scale.} With Calabro sparsification and $k\le c(L/\log L)^{1/3}$, set $b=4$ in~\eqref{eq:interp-parameters}. Then $q/n=O(k\sqrt{G/L})=O(c^{3/2})$. For small enough $c$, the binomial factor has logarithm at most $nH(q/n)+q\le n/2$, and the local factor adds at most $n/8$. The remaining costs contribute $o(n)$ to the exponent.

\paragraph{Linear clause density.} When $m=O(n)$, arbitrary original widths can be handled. Let $d=\floor{L^{1/8}}$. For a clause with more than $d$ literals, choose $d$ of them and branch: in one branch, replace the clause by the disjunction of the chosen literals; in the other, set all chosen literals to false and simplify. The branches partition the assignments. Along a path there are at most $m$ shortenings and at most $n/d$ fixing steps, and a path is determined by its length and the positions of its fixing steps, so the number of nodes is $2^{O((n/d)\log(d+2)+\log(n+2))}=2^{o(n)}$. Each leaf has at most $m$ clauses of width at most $d$, and Anthropic's clause-based bound~\cite{anth} counts it in time $2^{O(dm/\sqrt{\log m})}=2^{o(n)}$, including a power-of-two factor for free variables after simplification. This explains the arbitrary-density qualification in the width comparison~\cite{cip,li}.

\section{Logarithmic-width Set Cover and Subset Sum}\label{app:subset}

Cygan et al.~\cite[Theorems~4.11--4.12]{cygan} reduce Set Cover to Set Partitioning by taking the downward closure, then use a three-field Subset Sum encoding for each possible solution size. At logarithmic width the downward closure is polynomial in size, and Krauthgamer and Trabelsi~\cite[Figure~1]{kt} record the implication for \LogSeCoCo{}. The following single-instance version uses the same encoding and pads a cover with empty portions to reach the budget.

\begin{proposition}\label{prop:subset}
If Subset Sum with $p$ positive items and target $T$ can be solved in time $T^{1-\delta}\poly(p,\log T)$ for a constant $\delta>0$, then \LogSeCoCo{} is false.
\end{proposition}

\begin{proof}
Fix $C>0$ and an instance with $k\le C\log n$. Handle $n=0$ or $t=0$ directly and cap $t$ at $n$. Create an item for every nonempty portion $P\subseteq S_i$ of each input set, and add $t$ items for empty portions. Put $B=2^n$, $M=(n^2+n+1)B$, and use weights and target
\[
a_P=M+\abs{P}B+v(P),\qquad v(P)=\sum_{u\in P}2^{u-1},\qquad T=tM+(n+1)B-1.
\]
A cover within budget partitions $U$ into at most $t$ portions by choosing owners. Pad with empty portions to obtain $t$ items summing to $T$.

Conversely, $T<(t+1)M$ forces any solution to use at most $t$ items. For at most $t$ items the sum of the terms $\abs{P}B+v(P)$ is less than $M$, so exactly $t$ items are used. Their portions satisfy
\[
B\sum_P\abs{P}+\sum_Pv(P)=(n+1)B-1.
\]
Nonnegativity gives $\sum_P\abs{P}\le n$. The sum of the masks $v(P)$ ends in $n$ one-bits because it is $B-1$ modulo $B$. It adds $\sum_P\abs{P}$ powers of two, so at least $n$ powers are needed, and any carry would reduce their number. Thus there are exactly $n$ powers and no carries. The nonempty portions partition $U$, and their parents give a cover within budget.

There are at most $mn^C+t$ items and $\log T=n+O(\log n)$. For every fixed $C$, the assumed Subset Sum algorithm gives time $2^{(1-\delta)n}\poly(|I|)$ for this width, and in particular a uniform saving $\delta/2$. By \cref{rem:quantifiers} this refutes \LogSeCoCo{}.
\end{proof}


\end{document}